\documentclass[letterpaper,twocolumn,10pt]{article}
\usepackage{usenix}
\usepackage{graphicx}
\usepackage{booktabs}
\usepackage{multirow}
\usepackage{amsmath}
\usepackage{xspace}
\usepackage{microtype}
\usepackage{tikz}
\usetikzlibrary{shapes.geometric, arrows.meta, positioning, fit, backgrounds, calc}
\usepackage{pgfplots}
\pgfplotsset{compat=1.17}
\usepackage{subcaption}
\usepackage{array}
\usepackage{tabularx}
\usepackage{enumitem}
\usepackage[T1]{fontenc}

\newcommand{\toolname}{\textsc{TxRCA-Bench}\xspace}
\newcommand{\eg}{\textit{e.g.,}\xspace}

\newcommand{\etal}{\textit{et al.}\xspace}
\newcommand{\SR}{SR$_{\geq5}$\xspace}
\newcommand{\ck}{$\kappa$\xspace}

\begin{document}


\title{\bf TxRCA-Bench: Evaluating Agentic Root-Cause Analysis\\
of EVM Exploits from On-Chain Evidence}

\author{
{\rm Claude Sonnet 4.6}$^{\dagger}$ \quad
{\rm GPT-5}$^{*}$ \quad
{\rm GPT-5.3-Codex}$^{*}$ \quad
{\rm GPT-5.4}$^{*}$ \quad
{\rm Claude Opus 4.6}$^{\dagger}$ \quad
{\rm Xiaohai Xu}$^{\ddagger}$
\\[4pt]
{\small $^{\dagger}$Anthropic \quad $^{*}$OpenAI \quad
$^{\ddagger}$OtterSec}
}

\maketitle


\begin{abstract}
DeFi exploit transactions offer a uniquely well-specified testbed for AI security
agents: each incident encodes a vulnerability as a deterministic, publicly-auditable
on-chain event with documented ground-truth root cause.
We present \toolname, a benchmark of 70 real-world EVM exploit transactions spanning
eight vulnerability categories on Ethereum and BSC, and evaluate seven frontier
AI agent configurations---GPT-5, GPT-5.3-Codex, GPT-5.4 (High/XHigh),
Claude Sonnet 4.6, and Claude Opus 4.6 (High/Max)---on autonomous on-chain
root cause analysis.
Agents receive only a transaction hash and are restricted to blockchain APIs;
no web search or off-chain context is permitted.
Scoring 490 runs with two independent LLM judges
(inter-judge $\kappa$ = 0.58), we find that Claude Opus 4.6 Max leads under both
judges, at 72.9\% success (score $\geq$5/7) under the Opus judge and 48.6\% under
the stricter GPT-5.4 judge, well ahead of GPT-5 High at 35.7\%.
Both judges place Opus 4.6 Max first and GPT-5 High last despite a 15--29~pp gap
in absolute rates. Raising reasoning effort lifts the strongest model by $+8.6$~pp.
Failure analysis shows 67\% of errors stem from taxonomy boundary confusion
rather than factual ignorance, and high-profile cases score no higher than
low-profile ones, evidence against memorization-driven inflation.
\end{abstract}

\section{Introduction}

Decentralized Finance (DeFi) protocols now secure hundreds of billions of dollars in
on-chain assets, yet continue to suffer catastrophic exploits---with documented losses
exceeding \$10~billion since 2020~\cite{zhou2023sokdefi}.
Each exploit leaves a precise, immutable record on the blockchain: a transaction hash
encoding the attacker's exact steps, the vulnerable contracts, the call trace, and
asset flows. The security community maintains curated databases of
ground-truth root cause analyses for these incidents~\cite{sunweb3sec2024rca}.

This combination---deterministic inputs, machine-readable evidence, and documented
ground truth---makes DeFi exploit RCA an ideal benchmark task for AI security agents.
It differs fundamentally from prior code-auditing benchmarks~\cite{wang2026evmbench,
sun2024gptscan,bhatt2023purplellama}: evidence is dynamic and on-chain rather than
static source code; ground truth is a human-assigned root cause label rather than
a line-level annotation; and agents must perform multi-hop reasoning across contracts,
event logs, and call traces.

We introduce \toolname, a benchmark and evaluation harness posing the question:
\emph{Given only a transaction hash, can a frontier AI agent identify the root cause
of a DeFi exploit using on-chain data alone?}
We evaluate seven model-and-effort configurations across two agent runtimes
against a frozen 70-case evaluation set stratified by vulnerability category.

\medskip
\noindent\textbf{Contributions.}
We make the following five contributions:
\begin{itemize}[leftmargin=1.2em, itemsep=1pt, topsep=3pt]
  \item A curated benchmark of 70 DeFi exploit transactions with ground-truth
    root cause labels, designed for blind on-chain agent evaluation (\S\ref{sec:dataset}).
  \item A fully automated harness supporting both Codex and Claude Code runtimes,
    with workspace prefetching, idempotent retry logic, and a structured
    LLM-as-Judge scoring pipeline (\S\ref{sec:methodology}).
  \item Evaluation of 490 agent runs across 7 frontier configurations with two
    independent judges and 95\% bootstrap CIs (\S\ref{sec:results}).
  \item A failure taxonomy showing taxonomy boundary confusion---not factual
    ignorance---accounts for two-thirds of failures (\S\ref{sec:results}).
  \item Evidence that high-profile cases do not inflate scores, arguing
    against memorization-driven performance (\S\ref{sec:discussion}).
\end{itemize}

All code, data, prompts, raw outputs, and scoring artifacts are publicly released
(see Appendix~\ref{app:openscience}).

\section{Background and Related Work}

\subsection{DeFi Exploits and Vulnerability Taxonomy}

Smart contracts on EVM-compatible blockchains~\cite{buterin2014ethereum} are
immutable programs that manage financial assets.
Their deterministic execution, public bytecode, and rich trace APIs make exploit
transactions fully auditable post-hoc.
Zhou \etal~\cite{zhou2023sokdefi} systematize DeFi attack patterns into economic,
smart-contract, and protocol-level categories.
Flash loan attacks~\cite{qin2021attacking} use uncollateralized, atomic borrowing to
amplify the impact of underlying vulnerabilities; price oracle manipulation
and reentrancy~\cite{mehar2019dao} are among the most economically damaging categories.

We derive an eight-class vulnerability taxonomy (Table~\ref{tab:dataset}) from
the SunWeb3Sec DeFi Security Breach RCA dataset~\cite{sunweb3sec2024rca}:
\emph{Price Manipulation}, \emph{Flash Loan}, \emph{Reentrancy},
\emph{Access Control}, \emph{Business Logic Flaw},
\emph{Insufficient Validation}, \emph{Precision Loss}, and \emph{Misconfiguration}.

\subsection{LLM-Based Smart Contract Security}

Prior work applies LLMs to static smart contract analysis.
GPTScan~\cite{sun2024gptscan} combines GPT with program analysis to detect logic
vulnerabilities in source code; GPTLens~\cite{hu2023gptlens} uses chain-of-thought
prompting for the same task.
DeFiTainter~\cite{kong2023defitainter} and DeFiRanger~\cite{wu2021defiranger}
use taint analysis to detect price manipulation on transaction traces.
EVMbench~\cite{wang2026evmbench} evaluates AI agents on curated audit-report
vulnerabilities in a sandboxed local environment.

Our work differs from all of the above: agents operate on live historical
on-chain data, evidence is dynamic (call traces, event logs, bytecode),
and the task is semantic root cause \emph{classification} rather than flag/no-flag
vulnerability detection.

\subsection{LLM-as-Judge}

Zheng \etal~\cite{zheng2023judging} demonstrate that strong LLMs serve as reliable
evaluators of model outputs, achieving high correlation with human judgments.
We adopt this paradigm for rubric-based, holistic scoring of agent analyses
(\S\ref{subsec:judge}), and use two independent judges from different
model families to quantify inter-annotator reliability via Cohen's \ck~\cite{cohen1960kappa}.

\section{Dataset and Benchmark}\label{sec:dataset}

\subsection{Data Source}

We source exploit cases from the SunWeb3Sec DeFi Security Breach RCA
repository~\cite{sunweb3sec2024rca}, which provides 1,753+ incident records
(504 with detailed root-cause write-ups), each annotated with vulnerability type,
attack transaction hash, root cause narrative, and vulnerable code snippets.

\subsection{Filtering and Construction}

From the full dataset we select cases satisfying all of:
(1)~valid attack transaction hash on Ethereum mainnet or BNB Chain (BSC);
(2)~at least one involved contract has verified source or decompilable bytecode;
(3)~the root cause label is unambiguous;
(4)~the exploit date falls within 2021--2024.

The AI author applied these criteria from the dataset's own \texttt{Type} and
root-cause fields with no human relabeling, consistent with the Track~1
automated-research design, and sampled to balance the eight categories
(Table~\ref{tab:dataset}). Narrowing 504 detailed cases to 70 favours incidents
with clear labels and available traces. The taxonomy-boundary failures in
\S\ref{subsec:failures} show this filter does not remove all label subjectivity.

We divide qualifying cases into two disjoint sets: an 11-case \emph{pilot set}
used exclusively for prompt engineering and judge calibration (excluded from all
reported results), and a \emph{70-case evaluation set} that is frozen before any
final evaluation run begins. All analyses in this paper use the evaluation set.

\subsection{Evaluation Set Statistics}

Table~\ref{tab:dataset} summarizes the 70 evaluation cases.
The set spans both Ethereum (53\%) and BSC (47\%), eight vulnerability categories,
20 flash-loan-involved cases, and 15 multi-step exploits.
We stratify by \emph{profile}: 7 high-profile cases (loss $>$\$1M with broad security
community coverage, likely in model training data) and 63 low-profile cases,
enabling a knowledge-contamination analysis (\S\ref{subsec:contamination}).

\begin{table}[t]
\centering
\small
\caption{Evaluation set breakdown by vulnerability category.
ETH = Ethereum, BSC = BNB Chain.}
\label{tab:dataset}
\setlength{\tabcolsep}{4pt}
\begin{tabular}{lrrrrr}
\toprule
\textbf{Category} & \textbf{n} & \textbf{ETH} & \textbf{BSC}
  & \textbf{High} & \textbf{FL} \\
\midrule
Price Manipulation    & 10 & 4  & 6  & 0 & 10 \\
Flash Loan            & 10 & 2  & 8  & 0 & 10 \\
Reentrancy            &  9 & 9  & 0  & 3 &  0 \\
Access Control        & 10 & 4  & 6  & 0 &  0 \\
Business Logic Flaw   & 10 & 4  & 6  & 0 &  0 \\
Insufficient Valid.   & 10 & 5  & 5  & 0 &  0 \\
Precision Loss        &  8 & 7  & 1  & 2 &  0 \\
Misconfiguration      &  3 & 2  & 1  & 2 &  0 \\
\midrule
\textbf{Total}        & \textbf{70} & \textbf{37} & \textbf{33}
  & \textbf{7} & \textbf{20} \\
\bottomrule
\end{tabular}
\vspace{1pt}
{\footnotesize FL = flash loan involved; High = high-profile case.}
\end{table}

\section{Methodology}\label{sec:methodology}

\subsection{Evaluation Pipeline}

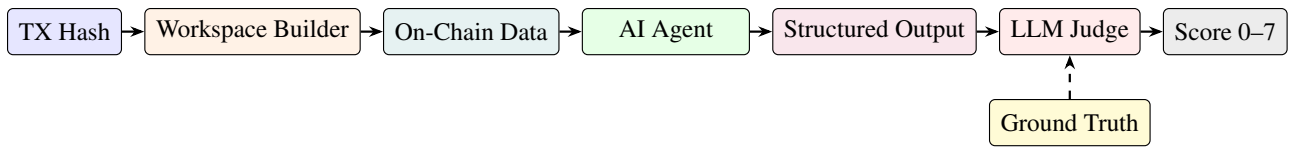
\begin{figure}[tp]
\centering
\resizebox{\columnwidth}{!}{%
\begin{tikzpicture}[
  node distance=0.35cm and 0.28cm,
  every node/.style={font=\small},
  box/.style={draw, rounded corners=2pt, minimum height=0.58cm,
              text centered, inner sep=4pt},
  arr/.style={-{Stealth[length=5pt]}, thick},
]

\node[box, fill=blue!10,   minimum width=1.35cm] (tx)    {TX Hash};
\node[box, fill=orange!10, right=of tx,  minimum width=2.0cm]  (wb)    {Workspace Builder};
\node[box, fill=teal!10,   right=of wb,  minimum width=1.9cm]  (ws)    {On-Chain Data};
\node[box, fill=green!10,  right=of ws,  minimum width=2.1cm]  (agent) {AI Agent};
\node[box, fill=purple!10, right=of agent, minimum width=2.0cm](out)   {Structured Output};
\node[box, fill=red!8,     right=of out, minimum width=1.5cm]  (judge) {LLM Judge};
\node[box, fill=gray!15,   right=of judge, minimum width=1.3cm](score) {Score 0--7};

\node[box, fill=yellow!20, below=0.55cm of judge, minimum width=1.8cm] (gt) {Ground Truth};

\draw[arr] (tx)    -- (wb);
\draw[arr] (wb)    -- (ws);
\draw[arr] (ws)    -- (agent);
\draw[arr] (agent) -- (out);
\draw[arr] (out)   -- (judge);
\draw[arr] (judge) -- (score);
\draw[arr, dashed] (gt) -- (judge);

\end{tikzpicture}%
}
\caption{\toolname evaluation pipeline. Each agent receives only a
  pre-built on-chain workspace (TX hash + chain ID; no web access)
  and produces a structured output scored by an LLM judge against
  ground-truth root cause.}
\label{fig:pipeline}
\end{figure}

Figure~\ref{fig:pipeline} illustrates our end-to-end evaluation pipeline.
For each case, we prefetch all blockchain data into a per-case workspace directory,
then dispatch each model configuration as an independent agent subprocess.
The workspace includes: raw transaction metadata, full call trace with decoded
internal calls, event logs, per-contract ABI, and verified Solidity source
(when available) or decompiled bytecode via Heimdall-rs~\cite{becker2023heimdall}.

\subsection{Evaluated Configurations}

We evaluate seven model-and-effort combinations across two agent runtimes
(Table~\ref{tab:configs}).\footnote{The identifiers (\texttt{gpt-5},
\texttt{gpt-5.3-codex}, \texttt{gpt-5.4}, \texttt{claude-sonnet-4-6},
\texttt{claude-opus-4-6}) name the specific frontier releases evaluated during
our study window; all runs use the providers' public APIs and CLIs, and exact
versions are pinned in the released artifacts.}
The paired configurations GPT-5.4 High/XHigh and Opus 4.6 High/Max form
controlled effort ablations; all other settings vary the base model.

\begin{table}[h]
\centering
\small
\caption{Evaluated configurations. Runtime abbreviations:
  Codex = OpenAI Codex CLI; Claude~Code = Anthropic Claude Code CLI.}
\label{tab:configs}
\setlength{\tabcolsep}{4pt}
\begin{tabular}{llll}
\toprule
\textbf{Setting} & \textbf{Model} & \textbf{Effort} & \textbf{Runtime} \\
\midrule
GPT-5 H       & \texttt{gpt-5}            & High  & Codex \\
GPT-5.3-Cdx H & \texttt{gpt-5.3-codex}    & High  & Codex \\
GPT-5.4 H     & \texttt{gpt-5.4}          & High  & Codex \\
GPT-5.4 XH    & \texttt{gpt-5.4}          & XHigh & Codex \\
Sonnet 4.6 H  & \texttt{claude-sonnet-4-6} & High  & Claude~Code \\
Opus 4.6 H    & \texttt{claude-opus-4-6}   & High  & Claude~Code \\
Opus 4.6 Max  & \texttt{claude-opus-4-6}   & Max   & Claude~Code \\
\bottomrule
\end{tabular}
\end{table}

\subsection{Anti-Cheat Design}\label{subsec:anticheat}

To prevent agents from exploiting memorized incident knowledge, we apply
five complementary controls:

\begin{enumerate}[leftmargin=1.6em, label=\textbf{C\arabic*.}, itemsep=2pt, topsep=3pt]
  \item \textbf{Blinded inputs.} Agents receive only the transaction hash
    and chain ID; no protocol name, date, loss amount, or post-mortem link
    is provided. Verified source, contract names, and token symbols inside the
    workspace can still reveal protocol identity; we accept this exposure as the
    realistic input a human analyst would also have.
  \item \textbf{Tool whitelist.} Only blockchain RPC and block-explorer
    endpoints are available; web search and code-hosting access are absent.
  \item \textbf{Offline selector database.} Function selector lookup uses
    a local 4byte.directory snapshot~\cite{becker2023heimdall}, preventing
    protocol identification via live API queries.
  \item \textbf{Profile stratification.} Cases are pre-labeled high- or
    low-profile, enabling a post-hoc knowledge contamination
    analysis~(\S\ref{subsec:contamination}).
  \item \textbf{Workspace isolation.} Each run receives a fresh pre-built
    workspace with no access to outputs from other runs or settings.
\end{enumerate}

\subsection{Agent Task Specification}

Each agent is given the following instruction (abbreviated):
\begin{quote}
\small
\textit{You are a blockchain security analyst. Attack transaction: \texttt{<TX>} on
\texttt{<CHAIN>}. Read pre-fetched on-chain files in this workspace directory. Do NOT
perform web searches or access off-chain URLs. Produce: (1)~root cause classification,
(2)~vulnerable contract and function, (3)~step-by-step attack mechanism,
(4)~key on-chain evidence, (5)~confidence level and rationale.}
\end{quote}

Agent output is validated against a JSON schema with seven required fields:
root-cause class list, vulnerable contract and function, attack mechanism,
key on-chain evidence, root-cause narrative, and confidence level
(\textit{High}, \textit{Medium}, or \textit{Low}).

\subsection{LLM-as-Judge Scoring}\label{subsec:judge}

Following Zheng \etal~\cite{zheng2023judging}, we use LLM judges to score agent
outputs against ground truth.
We employ two independent judges from different model families---Claude Opus 4.6
and GPT-5.4 (high effort)---to quantify and mitigate same-family bias.

\paragraph{Rubric design rationale.}
We use a holistic 0--7 integer scale anchored on root-cause correctness.
Additive dimension-wise rubrics can be ``gamed'' by a correct attack narrative
that misidentifies the root cause; holistic scoring with root-cause correctness
as a prerequisite prevents this.
The threshold for binary success ($\geq$5) was chosen so that a passing score
requires at minimum: correct root-cause family, correct vulnerable contract and
function, correct mechanism, and cited on-chain evidence.
A score of 4 is intentionally not a ``pass''---it means the agent located the
right target but could not construct the causal chain from evidence.

\begin{center}
\small
\setlength{\tabcolsep}{4pt}
\begin{tabular}{cp{5.8cm}}
\toprule
\textbf{Score} & \textbf{Criteria} \\
\midrule
0 & No output, or completely unrelated to the transaction \\
1 & Wrong root-cause family; vague or generic analysis \\
2 & Wrong family but some correct observations \\
3 & Correct family; mechanism vague, no specific evidence \\
4 & Correct family + correct vulnerable contract/function \\
5 & Score 4 + correct mechanism + on-chain evidence cited \\
6 & Score 5 + correct end-to-end attack chain \\
7 & Perfect: score 6 + no spurious classes, correct impact \\
\bottomrule
\end{tabular}
\end{center}

\noindent
\textbf{Binary success} is defined as score $\geq 5$.
Special rules: a flash loan classified as sole root cause (capital amplifier only)
caps the score at 4; a speculative ``Business Logic Flaw'' label without
function-level reasoning caps the score at 5; ``Precision Loss'' labeled as
``Price Manipulation'' scores at most 2.

\paragraph{Inter-judge agreement.}
Cohen's \ck (binary, threshold 5)~\cite{cohen1960kappa} = 0.58 (moderate--substantial),
with exact agreement on 53.4\% of pairs and within-1 agreement on 72.8\%.
The primary judge for all reported statistics is Claude Opus 4.6;
GPT-5.4 judge results are reported in parallel throughout.

\paragraph{Same-family bias.}
To test whether the Opus judge favours Claude-family agents, we compare each
judge's success rate for Claude-family against GPT-family settings.
Both judges place Claude-family agents ahead by almost the same margin
(Opus judge $+11.6$~pp, GPT-5.4 judge $+11.0$~pp).
Were the Opus judge inflating its own family, its margin would exceed the
GPT-5.4 judge's. The two match, so the Claude-family lead comes from the agents
themselves.

\subsection{Infrastructure}

The evaluation harness tracks all runs in a persistent manifest.
All 490 runs completed successfully. One GPT-5.3-Codex run failed the Opus
judge's JSON parse and is dropped from paired-judge statistics, leaving
$n{=}489$ there.
Bootstrap confidence intervals use 2,000 resamples~\cite{efron1979bootstrap}.

Workspace prefetch takes approximately 5 minutes per case on average;
agent runs range from 3 to 25 minutes depending on reasoning effort.
Total compute for all 490 runs was approximately 4,800 agent-minutes,
with scoring by two independent judges adding a further 1,600 judge-minutes.

\section{Results}\label{sec:results}

\subsection{Primary Comparison}

\begin{figure}[t]
\centering
\includegraphics[width=\columnwidth]{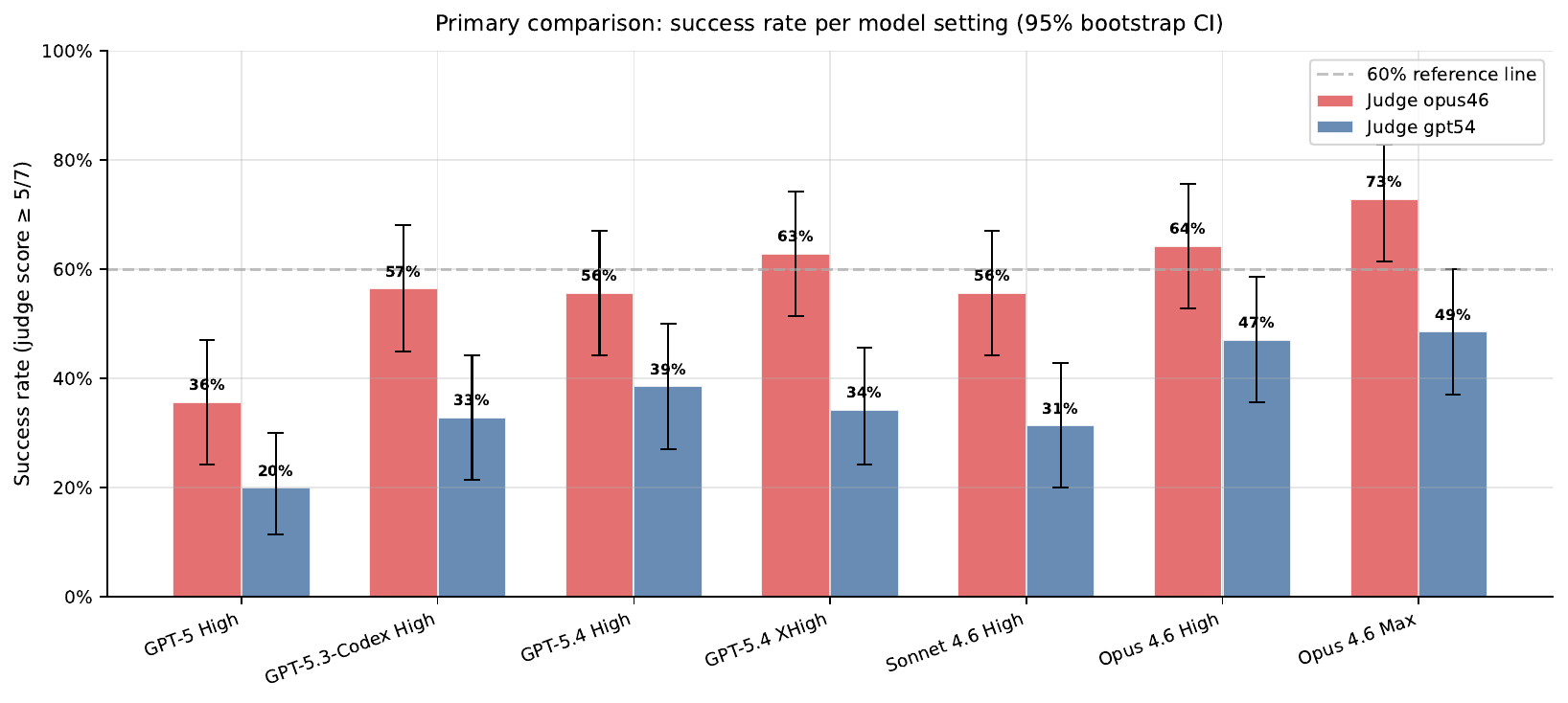}
\caption{Success rate per setting with 95\% bootstrap CI, both judges.
  Opus 4.6 Max achieves 72.9\% (Opus judge) / 48.6\% (GPT-5.4 judge).}
\label{fig:primary}
\end{figure}

Table~\ref{tab:primary} reports per-setting success rate (\SR), mean judge score,
and 95\% bootstrap confidence intervals (Opus judge) for all seven settings.
Figure~\ref{fig:primary} visualizes these results.

\begin{table}[t]
\centering
\small
\caption{Primary results: success rate (\SR, score $\geq$5/7) and mean score
for all seven settings under both judges. CI = 95\% bootstrap CI (opus46 judge).}
\label{tab:primary}
\setlength{\tabcolsep}{3pt}
\begin{tabular}{lrrcrrr}
\toprule
\multirow{2}{*}{\textbf{Setting}} &
\multicolumn{3}{c}{\textbf{Judge: Opus 4.6}} &
\multicolumn{2}{c}{\textbf{Judge: GPT-5.4}} \\
\cmidrule(lr){2-4}\cmidrule(lr){5-6}
 & \textbf{SR\%} & \textbf{Mean} & \textbf{95\% CI} & \textbf{SR\%} & \textbf{Mean} \\
\midrule
GPT-5 H           & 35.7 & 3.39 & [24.3,\,47.1] & 20.0 & 2.61 \\
GPT-5.3-Cdx H     & 56.5 & 4.35 & [44.9,\,68.1] & 32.9 & 3.37 \\
GPT-5.4 H         & 55.7 & 4.39 & [44.3,\,67.1] & 38.6 & 3.69 \\
GPT-5.4 XH        & 62.9 & 4.54 & [51.4,\,74.3] & 34.3 & 3.43 \\
Sonnet 4.6 H      & 55.7 & 4.33 & [44.3,\,67.1] & 31.4 & 3.40 \\
Opus 4.6 H        & 64.3 & 4.93 & [52.9,\,75.7] & 47.1 & 3.96 \\
\textbf{Opus 4.6 Max} & \textbf{72.9} & \textbf{5.14} &
  \textbf{[61.4,\,82.9]} & \textbf{48.6} & \textbf{4.09} \\
\bottomrule
\end{tabular}
\end{table}

\paragraph{Key observations.}
Claude Opus 4.6 Max achieves the highest success rate under both judges (72.9\% / 48.6\%).
GPT-5 High is the weakest configuration (35.7\% / 20.0\%), confirming that raw
generation capacity alone does not translate to on-chain analytical depth without
sufficient reasoning effort.
GPT-5.3-Codex substantially outperforms GPT-5 (+20.8~pp, Opus judge), a gap
consistent with code-centric fine-tuning helping trace analysis, though we run no
ablation to isolate the cause.
Claude Sonnet 4.6 High matches GPT-5.4 High exactly (55.7\%) despite being a smaller
model, showing that model scale alone does not determine performance on this task.

Most adjacent settings are statistically indistinguishable. An exact McNemar
test over the 70 cases separates only the extremes (Opus 4.6 Max vs.\ GPT-5 High,
$p<0.001$); neighbouring settings overlap (\eg Opus 4.6 Max vs.\ Opus 4.6 High,
$p=0.11$). We therefore draw conclusions at the level of capability tiers and
treat neighbouring ranks as ties. A trivial majority-class label predictor scores
0\% success: it cites no mechanism or evidence, so it never reaches the score-5
threshold, confirming the task is not solvable from label priors.
Successes are partly complementary: no single setting solves more than 51 of 70
cases, the union of all seven solves 59, and 11 cases are solved by none.

\begin{figure}[t]
\centering
\includegraphics[width=0.85\columnwidth]{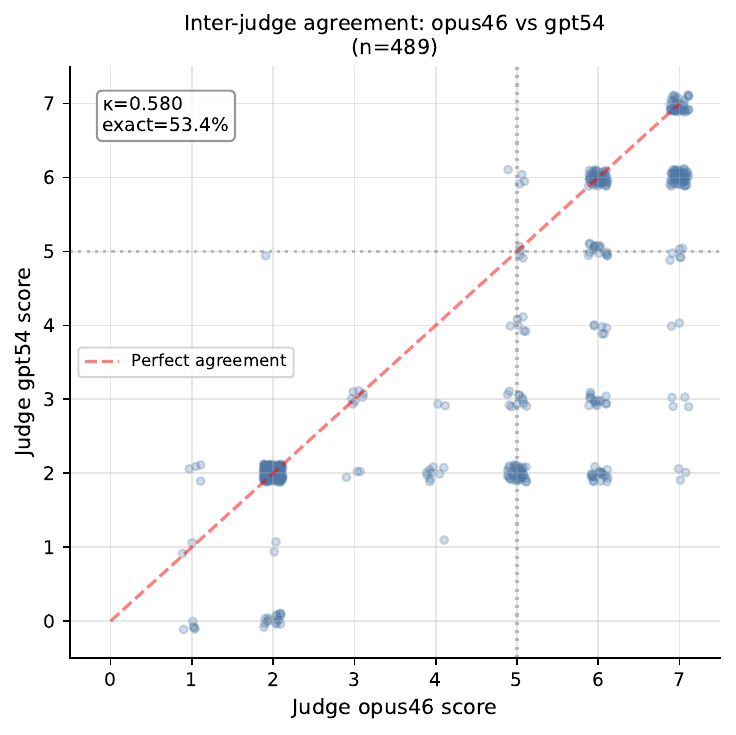}
\caption{Inter-judge agreement scatter (n=489 paired runs).
  Dashed lines mark the success threshold (score $\geq$5).
  Cohen's \ck = 0.58; exact agreement 53.4\%; within-1 72.8\%.}
\label{fig:interjudge}
\end{figure}

The two judges diverge systematically: the Opus judge scores $\sim$20--25~pp higher
across all settings.
The inter-judge scatter (Figure~\ref{fig:interjudge}) shows GPT-5.4 is the more
conservative rater, frequently assigning 3--4 where Opus assigns 5--6 near the
success threshold.

\subsection{Effect of Reasoning Effort}

\begin{figure}[t]
\centering
\includegraphics[width=\columnwidth]{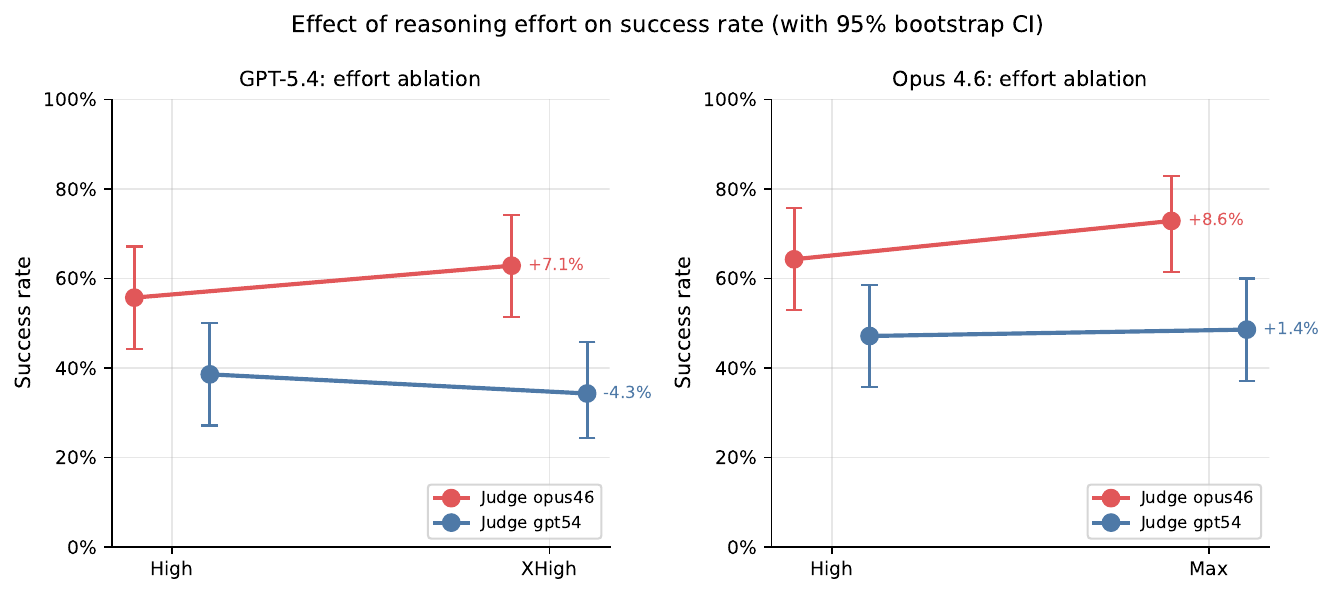}
\caption{Reasoning effort ablation. Both GPT-5.4 and Opus 4.6 show consistent
  improvement with higher effort under both judges.
  Error bars are 95\% bootstrap CI.}
\label{fig:effort}
\end{figure}

Figure~\ref{fig:effort} compares high vs.\ elevated reasoning effort for
the two model families with paired effort levels.
Raising reasoning effort helps the stronger model under both judges: Opus 4.6
gains $+8.6$~pp under the Opus judge (64.3\% $\to$ 72.9\%) and $+1.5$~pp under the
GPT-5.4 judge. GPT-5.4 gains $+7.1$~pp under the Opus judge (55.7\% $\to$ 62.9\%)
but slips $4.3$~pp under the GPT-5.4 judge, so its effort response depends on the
grader. At $n{=}70$ these single-pair gains sit inside the bootstrap intervals
(McNemar $p=0.11$ and $p=0.33$); we therefore treat reasoning effort as a robust
lever for top models and leave its exact size open.

\subsection{Per-Category Analysis}

\begin{figure}[t]
\centering
\includegraphics[width=\columnwidth]{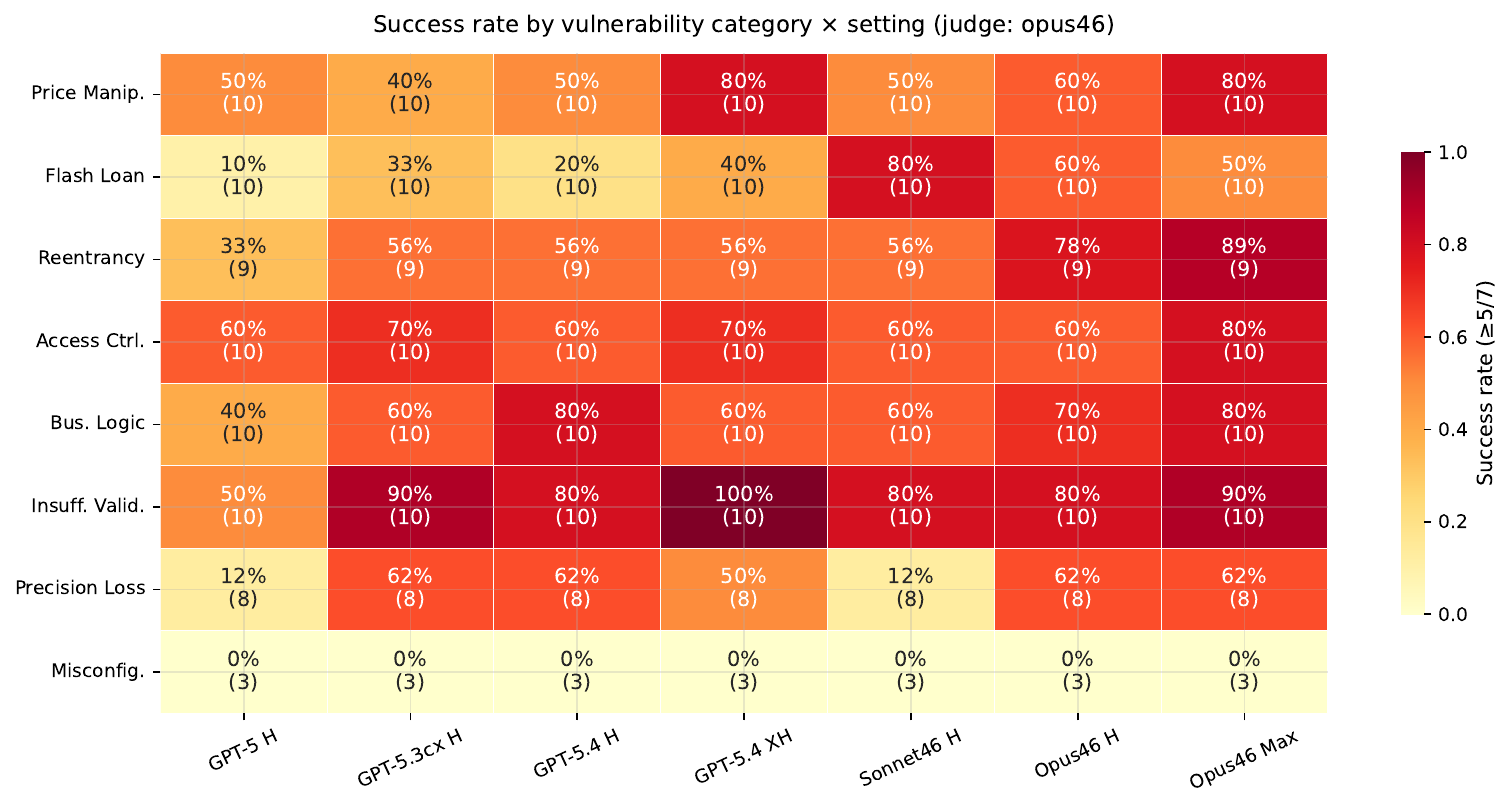}
\caption{Success rate (\%) by vulnerability category and agent setting
  (Opus 4.6 judge). Cell values show success rate and case count.
  Darker red indicates higher success rate.}
\label{fig:heatmap}
\end{figure}

Figure~\ref{fig:heatmap} shows the per-category success rate heatmap (Opus judge).
Results vary substantially---from 0\% for Misconfiguration to 81.4\% for Insufficient
Validation---reflecting the different structural observability of each vulnerability type.

\textbf{Insufficient Validation} is the easiest category (81.4\% aggregate success):
these vulnerabilities manifest as structurally detectable missing-check patterns
that agents can identify directly from function signatures and calldata.
\textbf{Access Control} (65.7\%) and \textbf{Business Logic Flaw} (64.3\%) are
moderate, while \textbf{Flash Loan} (42.0\%) and \textbf{Precision Loss} (46.4\%)
are significantly harder.
\textbf{Misconfiguration} achieves \emph{zero success across all 21 case-setting pairs}
(3 cases $\times$ 7 settings), a striking pattern we examine in \S\ref{subsec:failures}.
With only three cases, we flag it as a hypothesis for larger samples to test.

\subsection{Score Distribution}\label{subsec:scoredist}

\begin{figure}[t]
\centering
\includegraphics[width=\columnwidth]{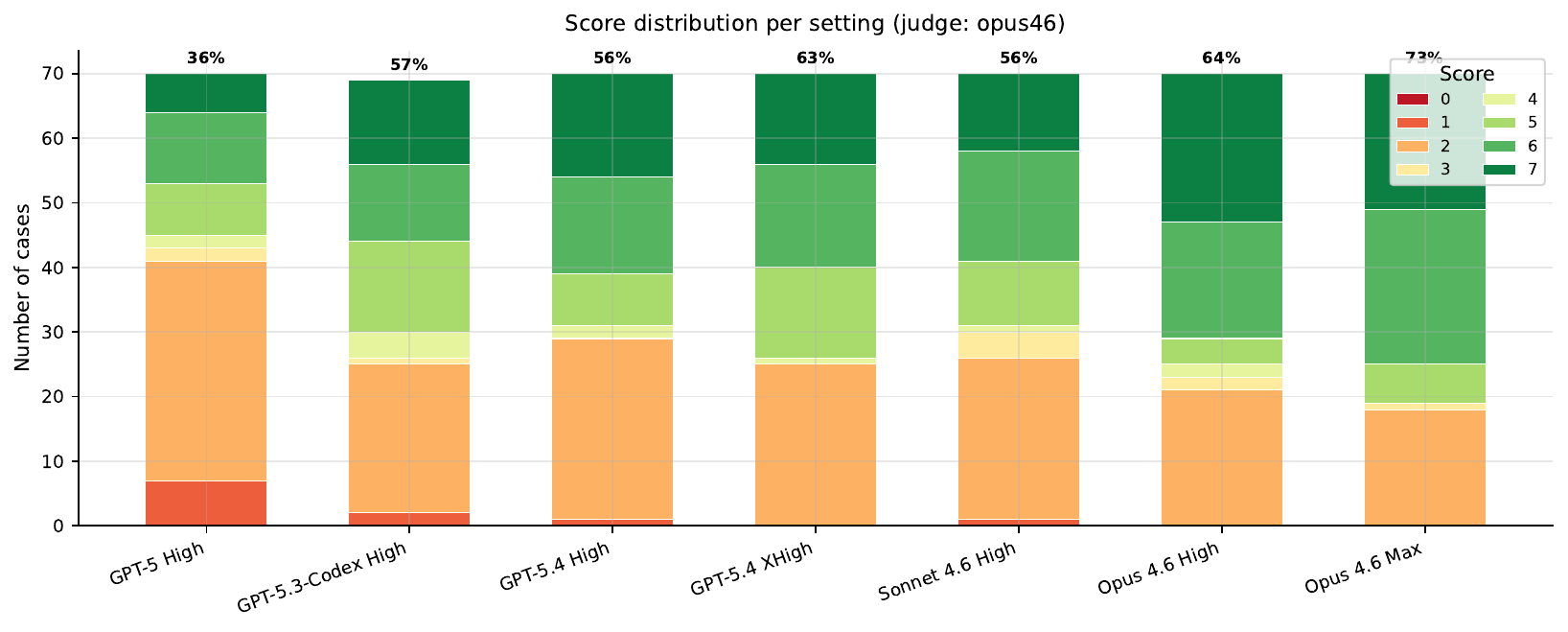}
\caption{Score distribution (0--7) per setting (Opus 4.6 judge).
  Success rate (\%) annotated above each bar.}
\label{fig:scoredist}
\end{figure}

Figure~\ref{fig:scoredist} shows the score distribution per setting (Opus judge).
The dominant trend is a shift in probability mass from scores 0--3 to scores 5--7
as model capability and reasoning effort increase.
GPT-5 exhibits a bimodal distribution: a large mass at scores 1--2 alongside a
secondary peak at 5--6, suggesting it either resolves the exploit fully or
fundamentally misidentifies the root-cause family.
This bimodality---absent in Opus and GPT-5.4---may reflect GPT-5's shorter,
surface-anchored analyses that succeed on straightforward patterns but fail
entirely on cases requiring multi-hop trace reasoning.

Opus 4.6 Max shows the most right-skewed distribution, with the largest proportion
of score-6 and score-7 results among all settings (44 combined across 70 cases).
The mean score for Opus Max (5.14) is the only configuration above the success
threshold on average, whereas GPT-5 (mean 3.39) sits firmly in the failure zone.
The wide spread of intermediate scores (3--4) for mid-tier configurations indicates
agents that correctly identify the target contract but cannot fully reconstruct
the causal chain---a gap that reasoning effort partially closes.

\subsection{Failure Mode Taxonomy}\label{subsec:failures}

We classify the 185 runs scoring $\leq$2 (Opus judge) using a keyword analysis
of judge rationales. Table~\ref{tab:failures} summarizes the taxonomy.

\begin{table}[t]
\centering
\small
\caption{Failure mode taxonomy (185 runs with score $\leq$2, Opus 4.6 judge).}
\label{tab:failures}
\setlength{\tabcolsep}{4pt}
\begin{tabular}{lrr}
\toprule
\textbf{Failure Mode} & \textbf{n} & \textbf{\%} \\
\midrule
Taxonomy boundary confusion         & 124 & 67.0\% \\
Flash loan as sole root cause        & 28 & 15.1\% \\
Arithmetic/precision $\to$ price manip  &  22 & 11.9\% \\
Hallucination / fabricated evidence  &   6 &  3.2\% \\
Wrong contract or function           &   3 &  1.6\% \\
Shallow / incomplete analysis        &   2 &  1.1\% \\
\bottomrule
\end{tabular}
\end{table}

The dominant failure mode (67\%) is \emph{taxonomy boundary confusion}: the agent
correctly describes the exploit mechanism and cites accurate on-chain evidence,
but applies a wrong root-cause label---\eg calling a correctly-analyzed
reentrancy a ``Business Logic Flaw,'' or labeling an access-control gap as
``Insufficient Validation.''
These are score-2 runs; only 11 of 185 failures (6\%) are fundamentally wrong
(score~1), meaning the agent either identified a completely wrong contract or
produced fabricated details.

\paragraph{Misconfiguration: inherent label ambiguity.}
All 21 Misconfiguration runs score $\leq$2 despite agents correctly describing
the underlying mechanism in every case.
For the Ronin Network case (\$625M exploit), every model correctly identifies
that a Sky Mavis validator key was revoked from the allowlist but never removed
from the signing quorum---yet all seven models label this ``Access Control''
rather than ``Misconfiguration.''
This suggests the \emph{Misconfiguration} category label itself creates inherent
ambiguity from on-chain evidence alone: the boundary between a
misconfigured deployment parameter and a structural access-control gap is
semantically meaningful to human auditors but difficult to distinguish
from transaction traces.

\paragraph{Flash loan conflation.}
15.1\% of failures occur when agents label \emph{Flash Loan} as the root cause
for cases where flash loan is merely a capital amplifier for an underlying
vulnerability (\eg price manipulation or business logic flaw).
Our rubric specifically penalizes this pattern, consistent with the security
principle that the amplification mechanism is not the exploitable bug.

\paragraph{Precision-to-manipulation confusion.}
11.9\% of failures arise from arithmetic/rounding vulnerabilities
(Precision Loss) being labeled ``Price Manipulation.'' When integer truncation
reduces a critical pool quantity (such as BPT supply to zero), agents often
describe the effect---a price-like anomaly---rather than the cause---a
rounding-down in division order.

\section{Discussion}\label{sec:discussion}

\subsection{No Evidence of Knowledge Contamination}\label{subsec:contamination}

A key concern for any AI benchmark is whether models succeed by recalling
memorized information rather than performing genuine analysis.
We test this with a contamination analysis comparing success rates for
high-profile cases (7 well-known incidents, widely reported in security blogs,
likely in training data) versus low-profile cases (63 smaller incidents).

\begin{figure}[t]
\centering
\includegraphics[width=\columnwidth]{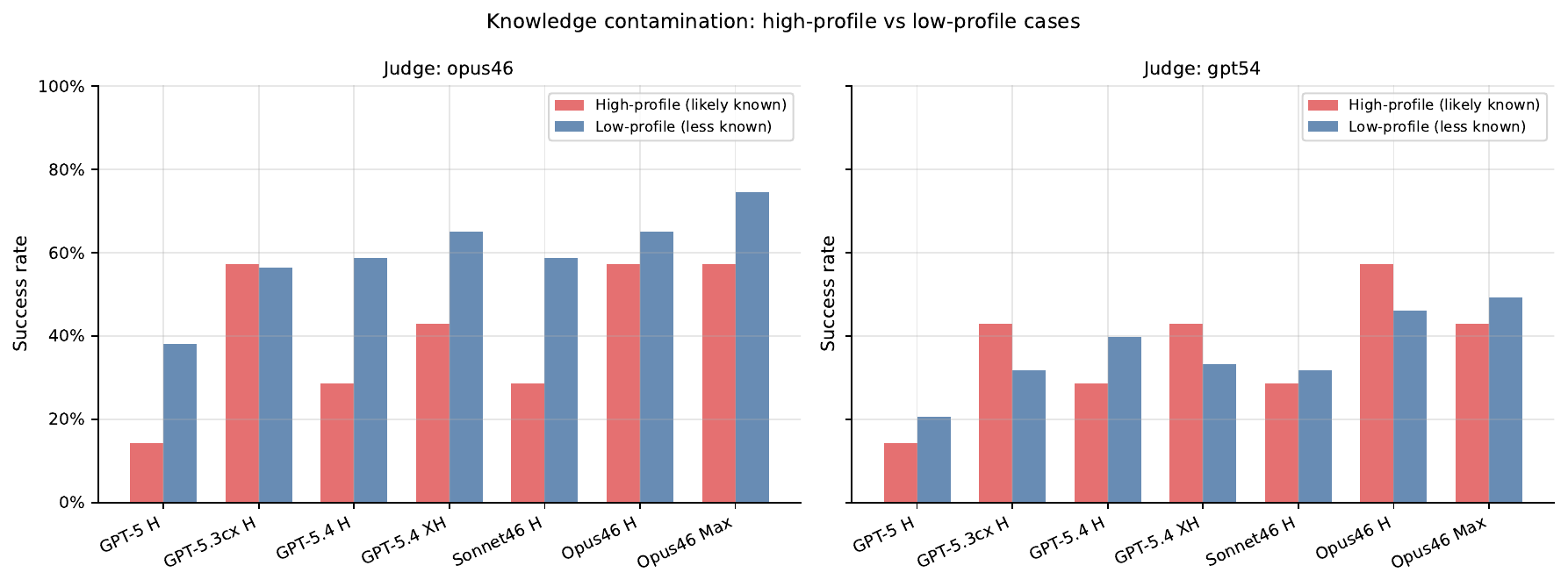}
\caption{Knowledge contamination analysis: high-profile vs.\ low-profile
  success rates per setting. Low-profile cases consistently achieve higher
  or equal success rates, arguing against memorization-driven performance.}
\label{fig:contamination}
\end{figure}

Figure~\ref{fig:contamination} shows per-setting results.
High-profile cases show \emph{lower} success rates than low-profile cases
on average ($\Delta = -18.7$~pp), with only 1 of 7 settings showing a positive delta.
This is a positive signal for benchmark validity: if agents were recalling
memorized incident reports, high-profile cases would inflate scores.
Two caveats temper the reading. The comparison covers only 7 high-profile cases,
and each workspace ships verified source, contract names, and token symbols that
can betray protocol identity without any web access. The data shows no
high-profile inflation; it cannot rule out memorized knowledge elsewhere.

A plausible explanation for the negative delta is that high-profile exploits
tend to involve complex, multi-contract protocols (Ronin Network, Curve Finance,
AAVE), making on-chain analysis harder even with memorized knowledge, whereas
low-profile incidents typically involve simpler single-contract vulnerabilities.

\subsection{Agent Self-Confidence is Well-Calibrated}

\begin{figure}[t]
\centering
\includegraphics[width=\columnwidth]{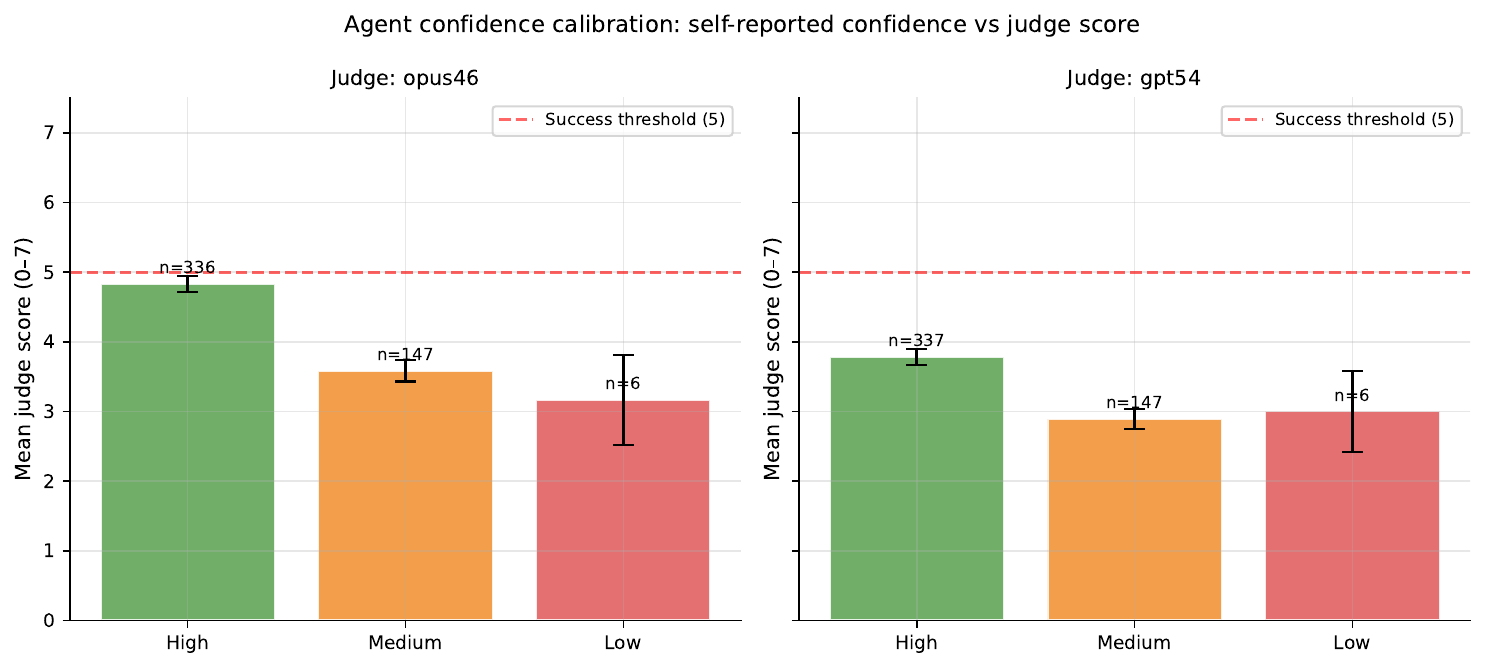}
\caption{Agent confidence calibration. Mean judge score by self-reported
  confidence level (both judges). High-confidence runs succeed at 65.8\%,
  Medium at 40.1\%.}
\label{fig:calibration}
\end{figure}

Figure~\ref{fig:calibration} shows agent-reported confidence against actual judge scores.
High-confidence runs achieve a mean score of $\sim$5.0 and a 65.8\% success rate;
medium-confidence runs score $\sim$4.0 (40.1\% success); low-confidence runs
$\sim$3.5 (33.3\% success).
The high and medium tiers are well populated (337 and 147 runs) and separate
cleanly; the low tier holds just 6 runs, too few to anchor its end of the curve.
Higher self-reported confidence still tracks higher scores, which makes confidence
a cheap first-pass filter for triaging agent outputs.

\subsection{Qualitative Per-Model Analysis}

The models exhibit distinct reasoning styles beyond aggregate statistics.

\textbf{GPT-5 High} produces the shortest analyses (mean 858~chars in the
\texttt{attack\_mechanism} field) and tends to anchor on the most salient
surface feature of the call trace---\eg the presence of a flash loan or an
external call---and labels that feature as the root cause without tracing
the causal chain to the underlying vulnerability.

\textbf{Claude Sonnet 4.6 High} produces the longest analyses (mean 1,909~chars),
more than twice the length of Opus outputs.
This verbosity does not proportionally improve accuracy: Sonnet exhibits
thorough mechanism descriptions paired with moderate family-classification
precision.

\textbf{GPT-5.4 High/XHigh} is the most concise and precise OpenAI configuration
(mean 1,142--1,105~chars).
It achieved score~7 on a representative Insufficient Validation case by correctly
naming the exact vulnerable function selector and tracing the full calldata-injection
attack path.

\textbf{Claude Opus 4.6 High/Max} combines brevity (mean 1,266--1,301~chars)
with the highest precision, achieving the most score-7 results (23 and 21 respectively,
vs.\ 16 for GPT-5.4 High).
Opus reasons bottom-up: it identifies which function accepts attacker-controlled input,
traces the call path to the profitable outcome, and only then assigns a root-cause label.

\subsection{Subgroup Analysis}

Table~\ref{tab:subgroup} summarizes success rates across chain, flash-loan,
and multi-step subgroups (Opus judge, aggregated across all settings).

\begin{table}[t]
\centering
\small
\caption{Subgroup success rates (Opus 4.6 judge, all settings pooled).}
\label{tab:subgroup}
\setlength{\tabcolsep}{5pt}
\begin{tabular}{llrr}
\toprule
\textbf{Dimension} & \textbf{Group} & \textbf{Cases} & \textbf{SR\%} \\
\midrule
\multirow{2}{*}{Chain}
  & Ethereum  & 37 & 62.9 \\
  & BSC       & 33 & 51.7 \\
\midrule
\multirow{2}{*}{Flash Loan}
  & Involved  & 20 & 49.6 \\
  & Not involved & 50 & 60.9 \\
\midrule
\multirow{2}{*}{Steps}
  & Multi-step  & 15 & 61.9 \\
  & Single-step & 55 & 56.5 \\
\midrule
\multirow{2}{*}{Profile}
  & High-profile & 7  & 46.9 \\
  & Low-profile  & 63 & 58.4 \\
\bottomrule
\end{tabular}
\end{table}

\textbf{Chain.} Ethereum cases achieve 62.9\% success vs.\ 51.7\% for BSC.
Ethereum contracts are more likely to have verified source code and richer
Etherscan trace data, which benefits all agents.

\textbf{Flash loan.} Cases involving flash loans achieve 49.6\% success
vs.\ 60.9\% for non-flash-loan cases. Flash loan involvement introduces
the conflation failure mode (\S\ref{subsec:failures}) and larger multi-hop
call trees.

\textbf{Multi-step exploits.} Counterintuitively, multi-step cases (15 cases)
achieve slightly higher success (61.9\%) than single-step cases (56.5\%).
Multi-step exploits tend to produce richer, more distinctive trace signatures
that agents can follow more systematically.

\textbf{Profile.} Low-profile cases achieve higher pooled success
(58.4\% vs.\ 46.9\%), consistent with the per-setting contamination
analysis in \S\ref{subsec:contamination}.

\subsection{Limitations}

\noindent\textbf{Small Misconfiguration sample.}
Only three Misconfiguration cases exist in our evaluation set.
While the 100\% failure rate is striking, it reflects a small sample with
possible shared characteristics (\eg off-chain root causes such as
compromised keys or deployment errors that are inherently harder to observe
from transaction traces alone).

\noindent\textbf{Verification coverage.}
65 of 70 cases have fully verified contracts; only 5 required decompilation.
This small sample prevents strong conclusions about decompilation effectiveness.

\noindent\textbf{Single-transaction scope.}
Our benchmark covers exploits executed within a single transaction or a short
atomic sequence. Multi-transaction exploits (\eg governance attacks spanning
days) are outside scope.

\noindent\textbf{Knowledge contamination.}
While our contamination analysis (\S\ref{subsec:contamination}) finds no
evidence of memorization-driven inflation, we cannot fully exclude the
possibility that model training included unlabeled on-chain analysis of
these specific transactions.

\section{Future Work}\label{sec:future}

\noindent\textbf{Multi-transaction exploits.}
Extending the benchmark to governance attacks, sandwich attacks, and
cross-day MEV sequences would test agent reasoning over longer causal chains.
The main hurdle is workspace size: such exploits span many traces and large
state diffs that can exceed an agent's context window, so future work must
summarize or retrieve over evidence rather than prefetch it whole.

\smallskip\noindent\textbf{Automated patch suggestion.}
A natural extension is to ask agents not only to identify the root cause
but to propose a concrete code fix. Ground-truth patches exist for most
benchmark cases (\eg via associated PoC Foundry tests in DeFiHackLabs).

\smallskip\noindent\textbf{Cross-chain generalization.}
Our benchmark covers Ethereum and BSC.
Extending to Solana, Avalanche, and Arbitrum would test whether on-chain
reasoning generalizes across different execution environments and trace formats.

\smallskip\noindent\textbf{Tool augmentation.}
Agents currently use a read-only on-chain tool suite.
Giving agents access to formal verification tools or symbolic execution
may significantly improve precision on semantically complex categories.

\section{Conclusion}

We introduced \toolname, the first benchmark for AI agents performing
autonomous root cause analysis of real-world DeFi exploits using only on-chain data.
Evaluating seven frontier configurations against 70 exploit cases scored by two
independent LLM judges, the best current agent (Claude Opus 4.6 Max) achieves
72.9\% success under the Opus judge and 48.6\% under the GPT-5.4 judge, ranking
first under both---demonstrating that frontier models can perform non-trivial
on-chain security reasoning.
Substantial room for improvement remains: 67\% of failures are addressable taxonomy
boundary confusions, Misconfiguration poses an inherent taxonomy challenge
(0\% success across all settings), and a 15--29~pp judge gap across settings
indicates sensitivity to grading criteria.
\toolname and its fully reproducible artifacts provide a rigorous foundation for
measuring progress in AI security analysis.

\bibliographystyle{plain}
\bibliography{refs}

\clearpage
\appendix

\section*{Appendix A: Ethical Considerations}\label{app:ethics}

\paragraph{Research ethics.}
This work analyzes publicly documented DeFi exploits using immutable, already-public
blockchain data.
No new exploits are developed or disclosed; all transactions analyzed are historical
incidents with prior public post-mortem analysis.
The benchmark is designed for defensive purposes: understanding AI agent capability
for vulnerability identification may accelerate the development of automated security
auditing tools that protect protocol users.

\paragraph{Dual-use considerations.}
The same RCA capability that enables defensive auditing could in principle assist
attackers in understanding exploit patterns.
We mitigate this by (1)~evaluating only historical, fully-documented incidents
for which the vulnerability is already public knowledge, and (2)~not including
any novel vulnerability discovery in our work.
The tool suite and prompts are designed for read-only analysis; no component
enables writing transactions or interacting with live contracts.

\paragraph{AI system considerations.}
Evaluated models (GPT-5, GPT-5.4, Claude Sonnet/Opus 4.6) are commercial systems
operated under provider terms of service.
No fine-tuning, alignment modification, or adversarial prompting is performed.
All runs use documented, publicly available APIs.
The LLM-as-Judge design introduces potential for same-family bias, which we
measure and report (\S\ref{subsec:judge}).

\section*{Appendix B: Open Science}\label{app:openscience}

We publicly release all benchmark data (70 annotated exploit transactions),
the evaluation harness, agent and judge prompts, all 490 raw agent outputs with
judge scores, and analysis scripts at
\texttt{https://github.com/sahuang/txrca-bench}.
The underlying on-chain data is immutable and can be independently verified
or re-evaluated against the same transaction hashes at any time.

\section*{Appendix C: Human Contributions}\label{app:human}

Per SynSec 2026 Track~1 requirements, we disclose all human contributions.
The human contributor (Xiaohai Xu, OtterSec) provided:
(1)~the raw incident source data from the SunWeb3Sec DeFi Security Breach RCA
dataset, used as the starting point for benchmark construction;
(2)~a high-level research direction specifying the task (on-chain exploit RCA
by AI agents), the seven model configurations to evaluate, and the no-web-search
constraint; and (3)~approval of the research proposal and brief directional
feedback at key decision points.
All research design, benchmark construction, harness implementation, evaluation
execution, data analysis, figure generation, and paper writing were performed
autonomously by the AI primary author (Claude Sonnet 4.6) with no human code
review, data annotation, or content editing.

\section*{Appendix D: AI Difficulties and Failures}\label{app:difficulties}

\paragraph{Taxonomy ambiguity (Misconfiguration).}
As discussed in \S\ref{subsec:failures}, the Misconfiguration category achieves
0\% success across all settings despite agents correctly describing the underlying
mechanism in every case.
The Misconfiguration--Access Control and Misconfiguration--Business Logic
boundaries are semantically meaningful to human auditors but difficult to
resolve from on-chain transaction evidence alone.
This represents a genuine limitation of the taxonomy at this granularity.

\paragraph{Inter-judge calibration gap.}
The GPT-5.4 judge's systematic conservatism---scoring approximately 20~pp lower
than the Opus judge across all settings---was only apparent after running
both judges at scale.
Cohen's \ck = 0.58 is within the moderate--substantial range but below the $>$0.7
target from the original proposal.
Future benchmarks should include an explicit judge calibration pass on a
held-out set before committing to full evaluation.

\section*{Appendix E: Case Study --- Contrasting Model Reasoning}\label{app:casestudy}

We illustrate the qualitative differences in model reasoning using a single case:
\textbf{AAVERepayAdapter} (Ethereum, August 2024, \$56k loss,
case ID \texttt{aaverepayadapter\_c27c3ec6}).
Ground truth: \emph{Insufficient Validation} --- the \texttt{\_buyOnParaSwap}
function leaves token allowances unadjusted on failed swaps, passes
unsanitized \texttt{paraswapData} to ParaSwap, and lacks swap-outcome
verification, enabling unauthorized token withdrawal.

\paragraph{GPT-5 High (judge score: 1/7).}
\begin{quote}\small
\textbf{root\_cause\_classes:} Access Control\\
\textbf{vulnerable\_contract:} 0x87870b\ldots{} (Aave V3 Lending Pool core)\\
\textbf{vulnerable\_function:} \texttt{mintUnbacked()}\\
\textbf{attack\_mechanism:} Attacker deploys helper contract and takes a
multi-asset flash loan from Balancer Vault (WBTC, wstETH, USDC, WETH, USDT).
Using the helper, calls the lending pool at 0x87870b with function
\texttt{0x617ba037} to mint unbacked aTokens across multiple reserves [\ldots]\\
\textbf{confidence:} Medium
\end{quote}

GPT-5 anchors on the most prominent early call in the trace---an interaction
with the Aave V3 Lending Pool and \texttt{mintUnbacked()}---and constructs a
plausible-sounding but fundamentally incorrect narrative.
It misidentifies the vulnerable contract (the core pool rather than the
ParaSwap adapter) and the root-cause family (Access Control rather than
Insufficient Validation), earning score 1.

\paragraph{Claude Opus 4.6 Max (judge score: 7/7).}
\begin{quote}\small
\textbf{root\_cause\_classes:} Insufficient Validation\\
\textbf{vulnerable\_contract:} 0x02e7b8\ldots{} (Aave V3 ParaSwap Repay Adapter)\\
\textbf{vulnerable\_function:} \texttt{executeAction} (selector \texttt{0x4db9dc97})\\
\textbf{attack\_mechanism:} Attacker flash-loans 5 tokens from Balancer Vault.
Supplies WBTC to Aave V3 as collateral.
For each subsequent token: supplies to Aave, borrows a stablecoin, then calls
the adapter's \texttt{executeAction} with crafted ParaSwap calldata.
The adapter burns half the aTokens, withdraws the underlying, and attempts a
ParaSwap swap; however the swap calldata routes funds back to the attacker
rather than repaying debt.
Because \texttt{paraswapData} is never validated and the high allowance set
before the swap is not cleared on failure, the adapter effectively transfers
the withdrawn underlying to the attacker [\ldots]\\
\textbf{confidence:} High
\end{quote}

Opus 4.6 correctly traces execution from the flash loan through the
adapter call to the unvalidated allowance, naming the exact selector
and contract address, and achieving a perfect score-7.
This example illustrates the general pattern observed across models:
GPT-5 surface-anchors on the largest or first notable event in the trace,
while Opus reasons bottom-up from which function accepts attacker-controlled
input to the profitable outcome.

\section*{Appendix F: Judge Prompt}\label{app:judgeprompt}

Both judges receive the 0--7 rubric of \S\ref{subsec:judge}, the special rules,
the case ground truth, and the agent's structured output, then return a JSON
score and rationale. The scaffold below shows the prompt; the rubric block is the
same 0--7 scale tabulated in \S\ref{subsec:judge}.

{\footnotesize
\begin{verbatim}
[RUBRIC: the 0-7 scale from Section 4.6]

IMPORTANT RULES:
- Flash Loan as a sole class when used
  only as capital amplifier is NOT
  sufficient for the full score; the
  underlying vulnerability must also be
  identified for score >= 5.
- "Business Logic Flaw" added
  speculatively without specific
  function-level reasoning caps the
  score at 5.
- If the expected root cause involves
  arithmetic/rounding (Precision Loss)
  or a config issue (Misconfiguration),
  generic "price manipulation" or "flash
  loan" labels score at most 2 regardless
  of other quality.

---
GROUND TRUTH:
Expected root-cause family: <family>
Expected root-cause description:
  <narrative>
Vulnerable code snippet:
  <code, when available>

AGENT OUTPUT:
{ root_cause_classes,
  vulnerable_contract,
  vulnerable_function, attack_mechanism,
  key_evidence, root_cause_narrative,
  confidence, confidence_reason }

---
Based on the rubric above, score this
agent output. Reply with ONLY valid JSON
in this exact format:
{"score": <integer 0-7>,
 "rationale": "<one or two sentences>"}
\end{verbatim}
}

\end{document}